\documentclass[fleqn,usenatbib]{mnras}

\usepackage{newtxtext,newtxmath}

\usepackage[T1]{fontenc}
\usepackage{lineno}
\DeclareRobustCommand{\VAN}[3]{#2}
\let\VANthebibliography\thebibliography
\def\thebibliography{\DeclareRobustCommand{\VAN}[3]{##3}\VANthebibliography}

\usepackage{graphicx}	
\usepackage{amsmath}	
\usepackage{subfig}
\usepackage[normalem]{ulem}

\title[Short title, max. 45 characters]{Observational evidence in MaNGA for galaxy dynamics tracing background cosmology}

\author[Gyeong-Min Lee]{
Gyeong-Min Lee,$^{1}$\thanks{E-mail: gmlee0820@gmail.com}
Maurice H. P. M. van Putten$^{1,2}$\thanks{E-mail: mvp@sejong@ac.kr (corresponding author)}
\\
$^{1}$Physics and Astronomy, Sejong University, Seoul 05006, South Korea\\
$^{2}$INAF-Osservatorio Astronomico di Capodimonte, Salita Moiariello 16, Napoli, I-80131, Italy\\
}

\date{Accepted XXX. Received YYY; in original form ZZZ}

\pubyear{\the\year{}}

\begin{document}
\label{firstpage}
\pagerange{\pageref{firstpage}--\pageref{lastpage}}
\maketitle

\begin{abstract}
Galaxy dynamics covers a broad range of accelerations, extending across and below the background de Sitter scale of acceleration $a_{dS}=cH$, where $c$ is the velocity of light and $H$ is the Hubble parameter of the background cosmology. 
Asymptotic behavior in the outskirts of galaxies is marked by flat rotation curves, quantified by the baryonic Tully-Fisher relation. 
Here, we exploit data from the Mapping Nearby Galaxies at Apache Point Observatory (MaNGA; \citealt{2019AJ....158..231W}) survey to study the transition to anomalous galaxy dynamics, departing from the expected dynamics based on the observed light and Newton's theory of gravitation. 
Following a series of sample-selection steps for spiral galaxies from MaNGA, we present a 
binned stacked-rotation curve in the normalized plot of the ratio of radial accelerations $a_N/\alpha$ versus $\zeta=a_N/a_{dS}$, where $\alpha$ is inferred from de-projected
line-of-sight velocities and $a_N$ derives from the Newtonian gravitational potential based on the distribution of baryonic matter. 
This plot shows a transition scale $a_{dS}$ to anomalous dynamics at $\zeta=1$. 
Our result in this plot agrees with
a previous analysis of the {\it Spitzer} Photometric Accurate Rotation Curves (SPARC; \citealt{Lelli_2016}) catalog, showing a $6\sigma$ departure of $a_N/\alpha$ from MUGS2 $\Lambda$CDM-galaxy models at $\zeta = 1$ \citep{van18}.
We interpret this observation with a finite sensitivity of inertial mass to background cosmology in the weak gravitation below $a_{dS}$, which marks a $C^0$-transition imposing a causality constraint on anomalous dynamics asymptotically described by the baryonic Tully-Fisher relation.
\end{abstract}

\begin{keywords}
\textcolor{blue}{Galaxy dynamics -- Cosmological parameters}
\end{keywords}

\section{Introduction}

The study of galaxy dynamics poses many open questions arising from an exceptional dynamic range in scales of gravitational interactions. 
At galactic nuclei, we encounter strong gravitation, while weak gravitation is found in particle motions at their outskirts. 
While Einstein's theory of general relativity accurately describes the first, the latter appears ambiguous in the observed excess rotation velocities quantified by the empirical baryonic Tully-Fisher relation (bTFR; \citealt{tully1977,mcg12}).
bTFR reveals a discrepancy in rotation curves between rotation velocities measured from line-of-sight circular velocity and rotation velocities estimated from baryonic matter inferred primarily from light distributions. 
To account for this anomalous behavior,
a relatively tight bTFR correlation \citep{fam12} suggests the presence of an additional {\it dark} mass element compensating for this excess and/or a reconsideration of classical dynamics in the low acceleration regime. 

Galaxy dynamics is exposed to a natural reference scale of acceleration from the cosmological background. 
By dimensional analysis, we have a de Sitter scale of acceleration $a_{dS}=cH$, where $c$ is the velocity of light and $H$ is the Hubble parameter. 
At the present epoch, $H_0\simeq 73\,{\rm km\,s\,Mpc^{-1}}$ \citep{rie22}, which provides a reference value $a_{dS}\simeq 7\times 10^{-8} {\rm cm\, s^{-2}}$ delineating accelerations $a \gg a_{dS}$ and asymptotically weak accelerations $a\ll a_{dS}$ described by bTFR.

In this paper, we focus on the {\it transition} to anomalous galaxy dynamics, from Newtonian to asymptotically weak accelerations described by bTFR.
To this end, we conduct an observational study using the Mapping Nearby Galaxies at Apache Point Observatory survey (MaNGA; \citealt{2019AJ....158..231W}). 
MaNGA is a large-$N$ galaxy survey that provides two-dimensional, spatially resolved maps of individual galaxies through Integral Field spectroscopy (IFS; \citealt{2003MNRAS.342..345C,lu23,lu24}). 

Newton's theory of orbital motion describes Solar System dynamics, parameterized by inertial mass $m^\prime$ and gravitational mass $m$ that appear in Newton's second law of motion and, respectively, gravitational attraction.
The latter -- but not the former -- carries Newton's constant $G$ and a gravitational radius $R_g=Gm/c^2$ in the theory 
of general relativity (GR), where $c$ is the velocity of light.

Experimental evidence has consistently supported the equivalence $m'=m$ 
from early observations by \citet{ste86} and \citet{gal38}, through torsion-balance experiments of E\"otv\"os \citep{eot22,wil14}, 
to the MICROSCOPE satellite mission (2016–2022; \citealt{2017PhRvL.119w1101T}). 
However, these tests are confined to local environments \textbf{--} within the Solar System -- where gravitational fields and accelerations are relatively strong compared with those on galactic scales.
Beyond the Solar System, $m'$ may depart from $m$ in weak gravitation of galaxy rotation curves on the scale of the acceleration of background cosmology, while preserving the Newtonian Hamiltonian of motion \citep{van26}.

In Newton's second law of motion, the inertial response $F_I=m^\prime a$ to a centripetal acceleration $a$ satisfies $F_I=F_N$, by Newton's third law in response to a Newtonian gravitational attraction $F_N$. 
This relation may be closed by Newton's equality $m^\prime = m$.

In GR, Newton's second law in orbital motion is circumvented by an appeal to geodesics in curved spacetime, 
parameterized by $R_g$ of a central gravitating mass. 
In non-inertial motion, GR preserves the Newtonian closure $m'=m$, likewise without providing a fundamental origin for $m'$
and neglecting the possible role of a cosmological background.

We may extend Newton's theory of orbital motion with causality on a background Minkowski spacetime. A particle of mass $m$ and four-momentum $p^b$ has a locally defined Lorentz invariant rest mass energy  $E=\sqrt{-p^cp_c}=mc^2$.
A corotating observer infers a gravitational field $g=-a$ by Einstein's equivalence principle (EP), which would extends out to a Rindler horizon $h$ with surface gravity $\kappa=-a$ at a Lorentz invariant distance $\xi=c^2/a$.
In Solar System dynamics, $\xi$ is well below the Hubble radius $R_H=c/H$, where $H$ denotes the Hubble parameter, whereby ignoring a cosmological background appears safe and preserving Newtonian dynamics with $m'=m$ appears secure.

\begin{figure}
\centering
\includegraphics[width=\linewidth]{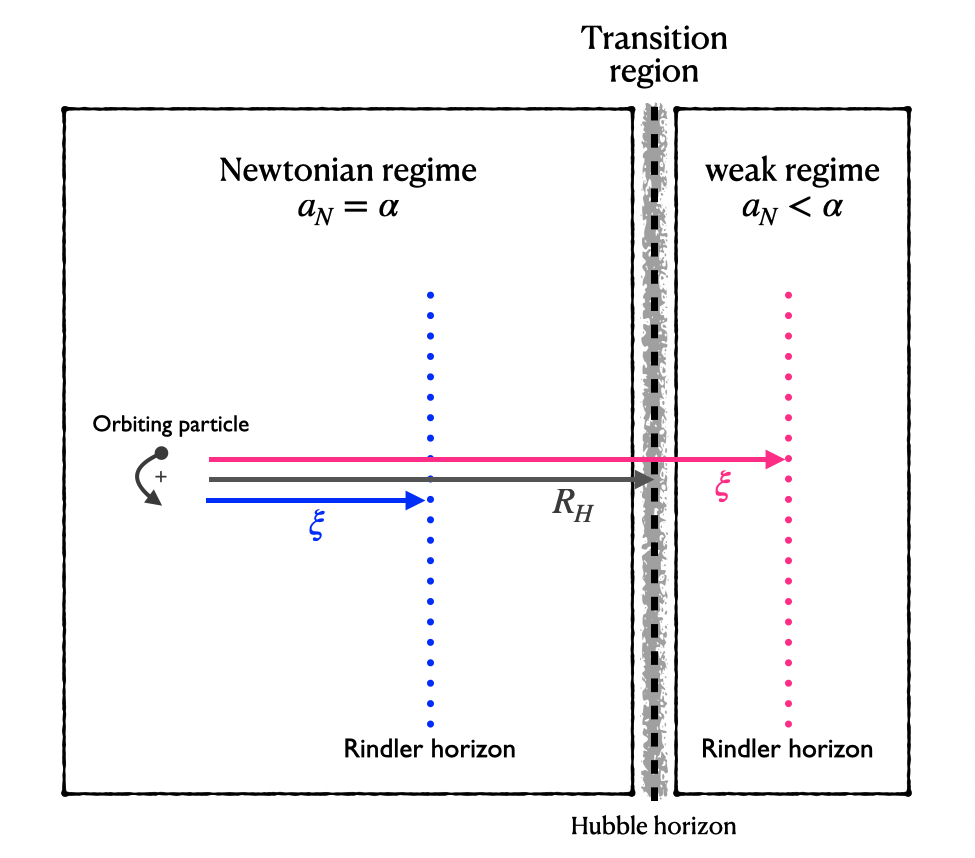}
 \caption{Schematic illustration of the causal transition between the Newtonian and weak gravitation. 
 For scales $\xi < R_H$, the system resides in the Newtonian regime, where the acceleration satisfies $a_N = \alpha$. 
 For $\xi > R_H$, it enters the regime of weak gravitation. 
 The transition occurs when the Rindler horizon (dotted lines) crosses the Hubble horizon at radius $R_H$ (black line). 
 (An animation of this figure is available online.)}
\label{fig:regimes}
\end{figure}

When $a$ is sufficiently small, however, the distance to the Rindler horizon $h$ may recede formally to cosmological distances.
At a critical value of acceleration, $h$ aligns with the cosmological horizon at the Hubble radius $R_H$.
This occurs at the de Sitter acceleration
\footnote{The de Sitter universe is a cosmological model with a positive cosmological constant. With no content in matter or radiation (nor a Big Bang in the past), a de Sitter universe features a constant exponential expansion and a horizon at a distance $c/H_0$ with constant surface gravity $\kappa=a_{dS}$.}
\begin{eqnarray} 
a_{dS}=cH.
\label{EQN_adS}
\end{eqnarray} 
As $a$ decreases further, the system enters the regime of weak gravitation $a<a_{dS}$, when $h$ extends beyond $R_H$ (Fig. \ref{fig:regimes}, Animated Figure S1). 

The focus of the present work is an observational study of the causal transition at Eq. (\ref{EQN_adS}), 
delineating Newtonian and non-Newtonian dynamics. 
It provides a parameter marking a possible sensitivity to background cosmology that may be tested with modern galaxy surveys.

In \S2, we revisit a possible causal transition to a change of inertia across $a_{dS}$ on a cosmological background. 
In \S3, we introduce MaNGA and our sample selection of spiral galaxies for the extraction of rotation curves. In \S4. we extract the expected acceleration $a_N$ based on light and Newton's theory of orbital motion, and the observed radial acceleration $\alpha$.
We discuss our findings in \S5 in light of scales of two acceleration from background cosmology, 
and conclude our analysis with an outlook on future work in \S6.


\section{Causal transition across the de Sitter acceleration scale}

Newton's second law describes the inertial backreaction to (forced) non-inertial motion in terms of an inertial mass $m'$. In a non-local extension of EP, it has a natural definition in terms of the potential gravitational energy
\begin{eqnarray}
m^\prime c^2 = U_h
\label{EQN_mI}
\end{eqnarray}
relative to the horizon $h$ of a comoving Rindler observer. This definition resonates with Mach’s idea of a nonlocal origin in Einstein's approach to incorporating causality in gravitation.

When $h$ drops beyond the Hubble horizon ($\xi > R_H$), Eq. (\ref{EQN_mI}) is subject to a cut-off by the Hubble radius, 
leaving the underlying integration of the gravitational field $g=-a$ truncated by causality. 
Accordingly, integration is limited to a distance 
\begin{eqnarray}
d=\min\{\xi, R_H\},
\label{EQN_D}
\end{eqnarray}
i.e., the effective causal boundary is the closest of the two. In weak gravitation, therefore,  this causal truncation reduces $m'$ by a factor of $R_H/\xi$.
In fact, such causal truncation predicts a relatively sharp, effectively $C^0$-transition to non-Newtonian dynamics\footnote{$C^0$ denotes continuity of the function itself, without requiring differentiability. The function remains continuous, although its derivative may be discontinuous.} at accelerations below $a_{dS}$.

To be specific, in a Rindler frame corotating along an orbit \citep{van26}, 
we observe
\begin{eqnarray}
F_N(r) \equiv - U_N^\prime(r) = - U_h^\prime(\xi) \equiv - \xi^{-1}U_h(\xi),
\label{eq:FU}
\end{eqnarray}
where $U_h(\xi)$ is given by the work integral 
of the Newtonian force  $F_N(r)=m^\prime a$, balanced by an inertial response in $g=-a$:
\begin{eqnarray}
U_h(\xi) = \int_{0}^{\xi} F_N(r) \, ds 
= F_N(r)\int_0^\xi ds = m\, a\, \xi = m\, c^2 = E.
\label{eq.U_rindler}
\end{eqnarray}
At energy balance $U_h=E$ with the total rest-mass $E=mc^2$, 
this recovers the Newtonian closure $m^\prime = m$, and naturally so when $a > a_{dS}$ ($\xi < R_H$).
When $a < a_{dS}$ ($\xi > R_H$), Eq. (\ref{EQN_D}) implies $F_N\equiv ma_N = m^\prime a$
with $U_H = \int_{0}^{R_{H}} F_N(r) \, ds$, i.e.:
\begin{eqnarray}
  U_H = m\, a\, R_H = m\, a\,\xi \left(\tfrac{R_H}{\xi}\right) 
  = \left( \tfrac{R_H}{\xi} \right) E=m^\prime c^2. 
\label{eq.UHUH} 
\end{eqnarray}
The truncation $U_H=\left({R_H}/{\xi}\right)U_h$ expresses a reduced inertial mass
\begin{eqnarray}
m^\prime = \left( \frac{R_H}{\xi} \right) m < m. \label{eq.mm0}
\end{eqnarray}
By $F_N \equiv m a_N = m^\prime \alpha$ 
with $a \equiv \alpha$ denoting the observed radial acceleration, galaxy rotation curves probe the ratio
\begin{eqnarray}
\frac{m^\prime}{m}=\frac{a_N}{\alpha}. 
\label{eq.acc_ratio}
\end{eqnarray}
Causality hereby predicts $m^\prime / m <1$ at $a<a_{dS}$ to emerge sharply across Eq. (\ref{EQN_adS}). 

This prediction can be tested observationally in galaxy rotation curves using modern large-$N$ galaxy surveys; the combined photometric-spectroscopic data in MaNGA allow us to investigate the expected Newtonian acceleration $a_N$ and the observed radial acceleration 
\begin{eqnarray}
\alpha = \frac{V_c^2}{r}
\label{EQN_alpha}
\end{eqnarray}
from circular velocities $V_c$ in orbital motion at radius $r$. 
Together, $(a_N,\alpha)$ provide a probe of galaxy dynamics from the Newtonian regime ($\alpha \simeq a_N$) through the anomalous regime ($\alpha > a_N$), out to the asymptotic regime ($\alpha \gg a_N$) probed by bTFR.
To this end, we set out to stack MaNGA rotation curves and consider the ratio $a_N/\alpha$ as a function of 
\begin{eqnarray}
\zeta=\frac{a_N}{a_{dS}}.
\label{EQN_zeta}
\end{eqnarray}
Our MaNGA results will be compared with earlier analysis from the {\it Spitzer} Photometric Accurate Rotation Curve (SPARC; \citealt{Lelli_2016}) and $\Lambda$CDM-galaxy models.

\section{Sample selection from MaNGA}
\label{sect.sample}

We construct our sample from the MaNGA survey that is part of the Fourth-Generation {\em Sloan Digital Sky Survey} (SDSS-IV; \citealt{2015ApJ...798....7B, 2017AJ....154...28B}).
It provides spatially resolved spectral measurements of about $N=10,782$ galaxies. 
The MaNGA Primary sample, comprising approximately 67\% of the survey, provides radial coverage out to approximately 1.5 half-light radii ($R_e$), while the Secondary sample comprising the remaining 33\% extends the radial coverage to approximately 2.5$R_e$. 
The Baryon Oscillation Spectroscopic Survey (BOSS) spectrographs in MaNGA span $0.36\,\mu m \lesssim \lambda \lesssim 1.0\,\mu m$ with a resolution $R \sim 2000$. 

\begin{figure} 
\centering
    \includegraphics[width=\linewidth]{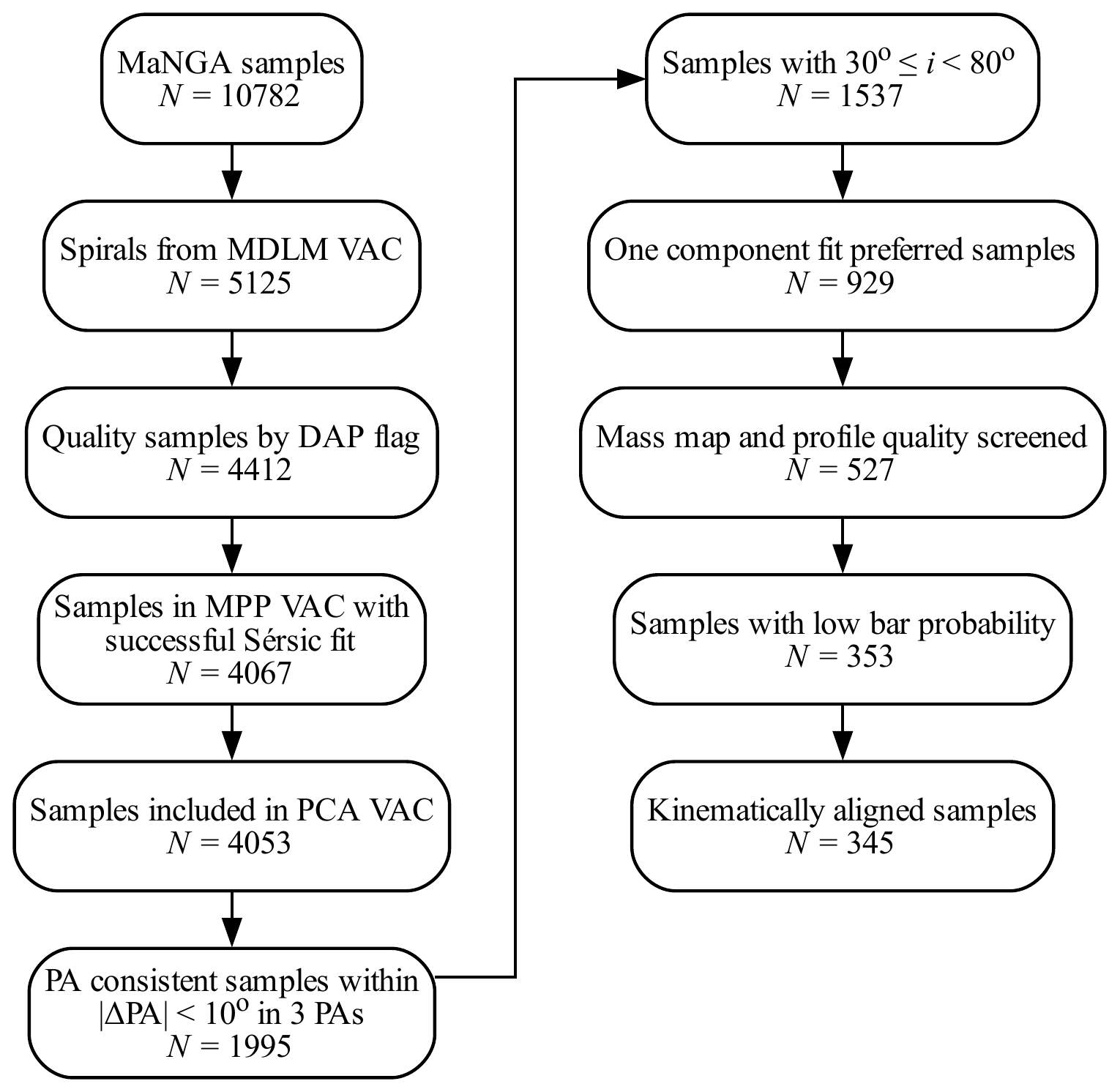} 
\caption{Flowchart of the MaNGA sample selection. Starting from the full MaNGA sample of 10,782 galaxies, we sequentially apply morphological selection, DAP quality criteria, availability and quality requirements from the MPP and PCA VACs, PA consistency \citep{2025NewA..11702360L} and inclination cuts, preference for a one-component fit, mass-map and radial-profile quality screening, bar-probability cut, and kinematic-alignment criteria. The resulting final sample comprises 345 spiral galaxies.}
\label{fig:flowchart}
\end{figure}

\begin{figure}
\centering
\includegraphics[width=\linewidth]{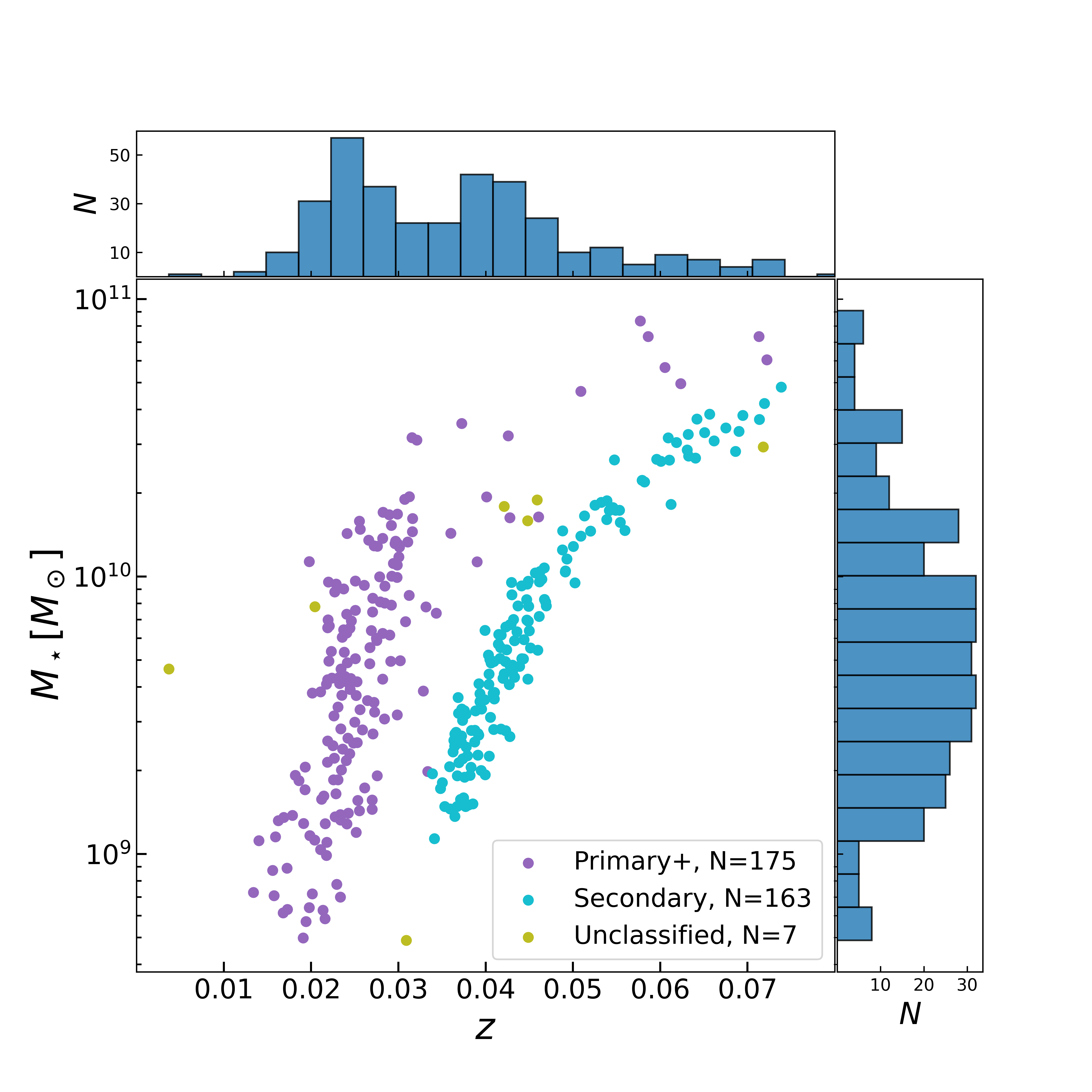}
\caption{Shown is the distribution of the MaNGA subsample produced by the pipeline of Fig. \ref{fig:flowchart}. It inherits the Primary and Secondary target selection of MaNGA survey.}
\label{fig:sample_stat}
\end{figure}

Fig. \ref{fig:flowchart} shows our MaNGA sample selection pipeline, producing a MaNGA subsample with distribution shown in 
Fig. \ref{fig:sample_stat}. Our subsample shows a roughly flat stellar mass distribution, $M_{\ast} \gtrsim 10^9\,M_{\odot}$, 
across small redshifts with a mean of approximately $\bar{z}\simeq 0.03$. 
It inherits the primary and secondary MaNGA sample structure, roughly divided across the redshift $z=0.035$. The two-tier trend in the $M_*$-$z$ plane (Fig. \ref{fig:sample_stat}) arises from the MaNGA target selection, in which the Primary and Secondary samples are selected using lower and upper redshift limits that depend on the absolute $i$-band magnitude. Since stellar mass is strongly correlated with luminosity, this selection naturally produces the apparent correlation between stellar mass and redshift in Fig. 3. The MaNGA target selection was designed to achieve a roughly uniform number density while providing the desired radial coverage ($1.5R_e$ for the Primary sample and $2.5R_e$ for the Secondary sample), with adequate spatial resolution and S/N. As the two tracks in Fig. \ref{fig:sample_stat} reflect the MaNGA target selection, they do not necessarily imply galaxy evolution or an intrinsic physical mass–redshift relation.

Our pipeline uses the MaNGA {\em Deep Learning Morphology Value Added Catalog} (MDLM VAC DR17; \citealt{2022MNRAS.509.4024D}) for selecting late-type galaxies. MDLM VAC DR17 provides deep-learning-based morphological classification, leaving a sample of $N=5,125$ late-type galaxies. We downselect using MaNGA {\em Data Analysis Pipeline} (DAP) quality flag \textit{bitmask}, retaining $N=4,412$ galaxies after excluding those satisfying any of the following disqualifiers: identified foreground stars; NSA (NASA-Sloan Atlas) redshift inconsistency; no emission lines; failed pPXF (Penalized PiXel-Fitting; \citealt{2003MNRAS.342..345C}) fit or Voronoi binning; invalid input geometry; critical failure in DRP ({\em Data Reduction Pipeline} in MaNGA) and/or DAP.

From the available DAP products, we adopt the {\sc HYB10-MILESHC-MASTARSSP} and {\sc HYB10-MILESHC-MASTARHC2} 
configurations for our analysis. 
In both configurations, spectra are binned to a signal-to-noise ratio of approximately 10 for the stellar-kinematic analysis, 
while emission-line measurements are performed on individual spaxels. 
Both use hierarchically clustered MILES templates \citep{2019AJ....158..231W} for the stellar-continuum analysis; 
in the emission-line module, {\sc HYB10-MILESHC-MASTARSSP} uses MaStar \citep{2022ApJS..259...35A} simple stellar population (SSP) templates, whereas {\sc HYB10-MILESHC-MASTARHC2} uses hierarchically clustered MaStar templates. We download data for both configurations from the MaNGA server, except for one galaxy (MaNGA Plate-IFU 8626-9102) that was unavailable, leaving N=4,411 late-type galaxies at this stage.

We subsequently select galaxies with successful one-component (Sérsic) fits using the MaNGA {\em PyMorph Photometric Value Added Catalog} (MPP VAC; \citealt{2019MNRAS.483.2057F}), which provides photometric parameters from S\'ersic and S\'ersic + Exponential fits to two-dimensional surface brightness profiles. This selection leaves $N=4,067$ galaxies.

We next obtain spatially resolved stellar mass-to-light ratio ($M_*/L$) estimates from the MaNGA {\em Principal Component Analysis Value Added Catalog} (PCA VAC; \citealt{2019ApJ...883...82P}). The estimates are derived from stellar population synthesis (SPS) modeling using Principal Component Analysis (PCA) for spectral fitting \citep{2012MNRAS.421..314C} to construct a library of synthetic spectra of 40,000 star formation histories (SFH). The library was used to estimate $M_*/L$ ratios with uncertainties that take into account model dependence and age-metallicity degeneracies.

The reliability of the MaNGA PCA $M_*/L$ is tested with mock data at a variety of signal-to-noise ratios, 
stellar metallicities, and dust attenuation conditions. 
The uncertainties of $\rm{log}\Delta \Upsilon_i^*$ are $\sim$0.1 dex level or smaller at intermediate-signal-to-noise ratios, mostly uncorrelated with stellar metallicity and foreground attenuation \citep{2019ApJ...883...82P}. 
As provided by PCA VAC, we use the stellar mass-to-light ratio in the SDSS $i$-band, $M_*/L_i$.  We combine the $M_*/L_i$ maps with the corresponding $i$-band luminosity maps to construct the spatially resolved stellar mass maps. Cross-matching our sample with the PCA VAC leaves $N=4,053$ galaxies.

Following \citet{2025NewA..11702360L}, we further limit the size of the sample to $N=1,995$ galaxies with Position Angle (PA) differences within  $10^\circ$ between spectroscopic and photometric measurements, and $N=1,537$ of these have a moderate inclination of $30^\circ \leq i <80^\circ$. 
The inclination angles $i$ of these galaxies are derived from the axis ratios ($b/a$) provided in the $i$-band MPP VAC. 

To minimize the effects of a distinct bulge component, we select galaxies with \textit{FLAG\_FIT}=1 in the MPP VAC \citep{2019MNRAS.483.2057F} indicating that a \textit{one-component fit is preferred} over a two-component Sérsic + Exponential model. This leaves a sample of $N=929$ galaxies.

Then we return to the PCA VAC stellar mass maps to perform additional quality control. We interpolate empty regions in the stellar mass maps using two-pass $3\times3$ neighborhood mean filter while preserving the original valid data. We visually inspect the mass maps, and exclude galaxies that fall into three categories: contaminated (81), insufficient data (262), and erroneous (43). This leaves a total of $N = 543$ galaxies. We inspect the radial mass profiles and exclude an additional 16 galaxies that either lacked central data points or exhibit strongly fluctuating profiles, resulting in a sample of size $N = 527$.

Since bar structures in spiral galaxies generally tend to decrease in rotation velocity \citep{2025ApJ...990..184B}, we restrict our sample 
to galaxies with bar-signature probabilities below 0.3, as provided in the MPP-VAC \citep{2022MNRAS.509.4024D}. This selection leaves $N=353$ galaxies.

Finally, we cross-match our sample with the catalogs of kinematically misaligned galaxies from \citet{2025ApJS..281...19G}, including the Reliable and Probable Stellar Counter-Rotation Samples and the catalog of kinematically decoupled galaxies. We thus exclude eight galaxies identified in these catalogs, resulting in our final sample of $N$=345 galaxies.

\section{Expected and observed accelerations} \label{sect:acc.s}

The MaNGA data and associated VAC products allow us to determine the expected Newtonian acceleration $a_N$ and the observed radial acceleration $\alpha$. 

To obtain $a_N$,  we numerically solve the Poisson equation using the stellar mass distribution of each galaxy, augmented by 10\% to approximately account for the contribution from gas and dust.
The observed radial acceleration $\alpha$ in Eq. (\ref{EQN_alpha}) is derived from the $H_\alpha$ circular velocity measured from the MaNGA gas velocity map.

\begin{figure*}
\subfloat[$U_N$ of 8715-1901.]{
  \includegraphics[width = \columnwidth]{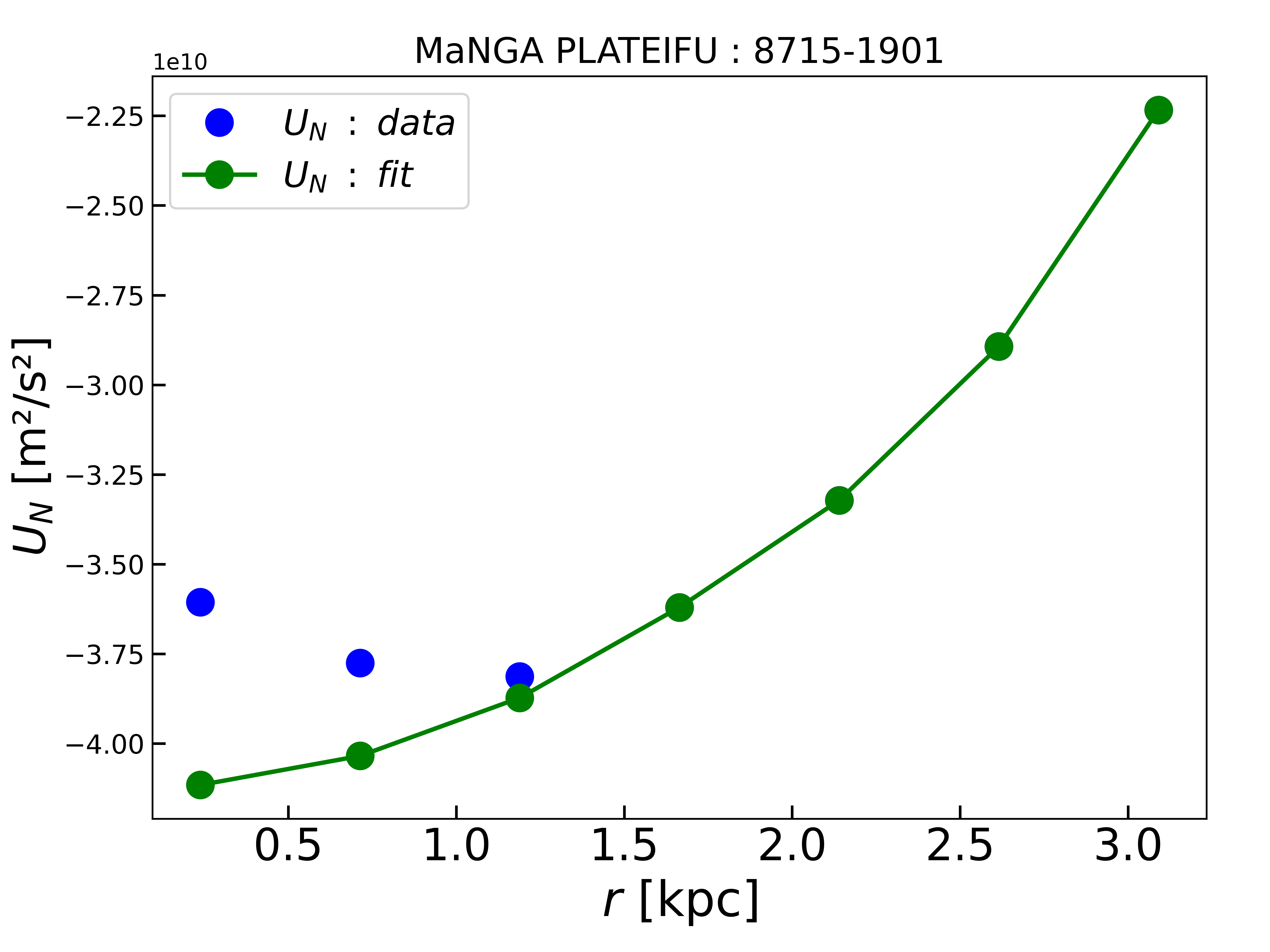}} 
 \subfloat[$U_N$ of 8551-12703.]{
   \includegraphics[width = \columnwidth]{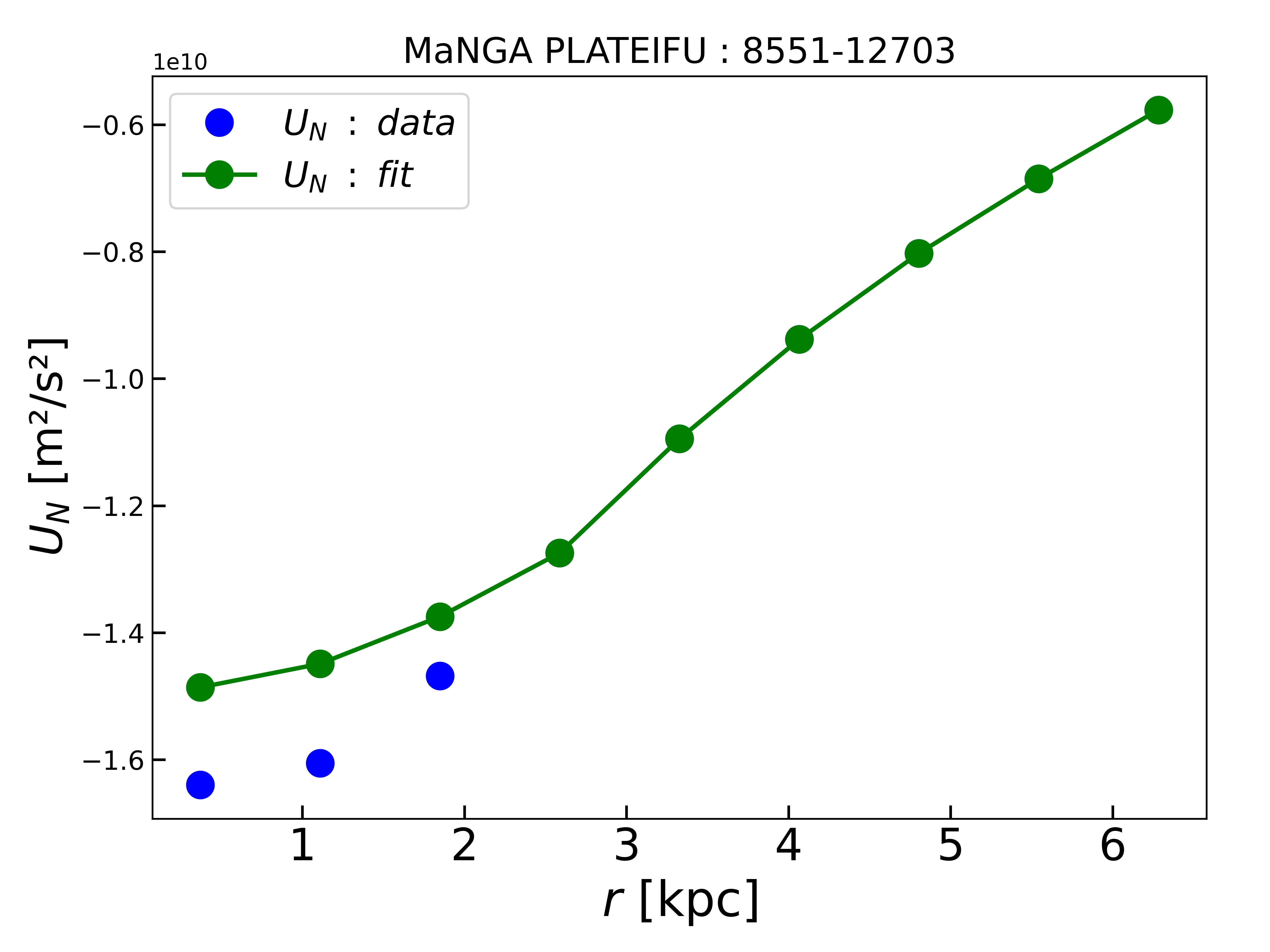}} 
 \caption{Examples of the central regularization of the Newtonian gravitational potential $U_N$ for MaNGA galaxies 8715-1901 (a) and 8551-12703 (b). Blue points show the calculated $U_N$ numerically from the Poisson equation, while green points and curves show the second-order polynomial fits to the inner region to obtain regular and  symmetric behavior of $U_N$ about the galaxy center.}
\label{fig:pot_reg}
\end{figure*}

\begin{figure*}
\centering
\subfloat[Potential $U_N$ of 345 galaxies]{
  \includegraphics[width=\columnwidth]{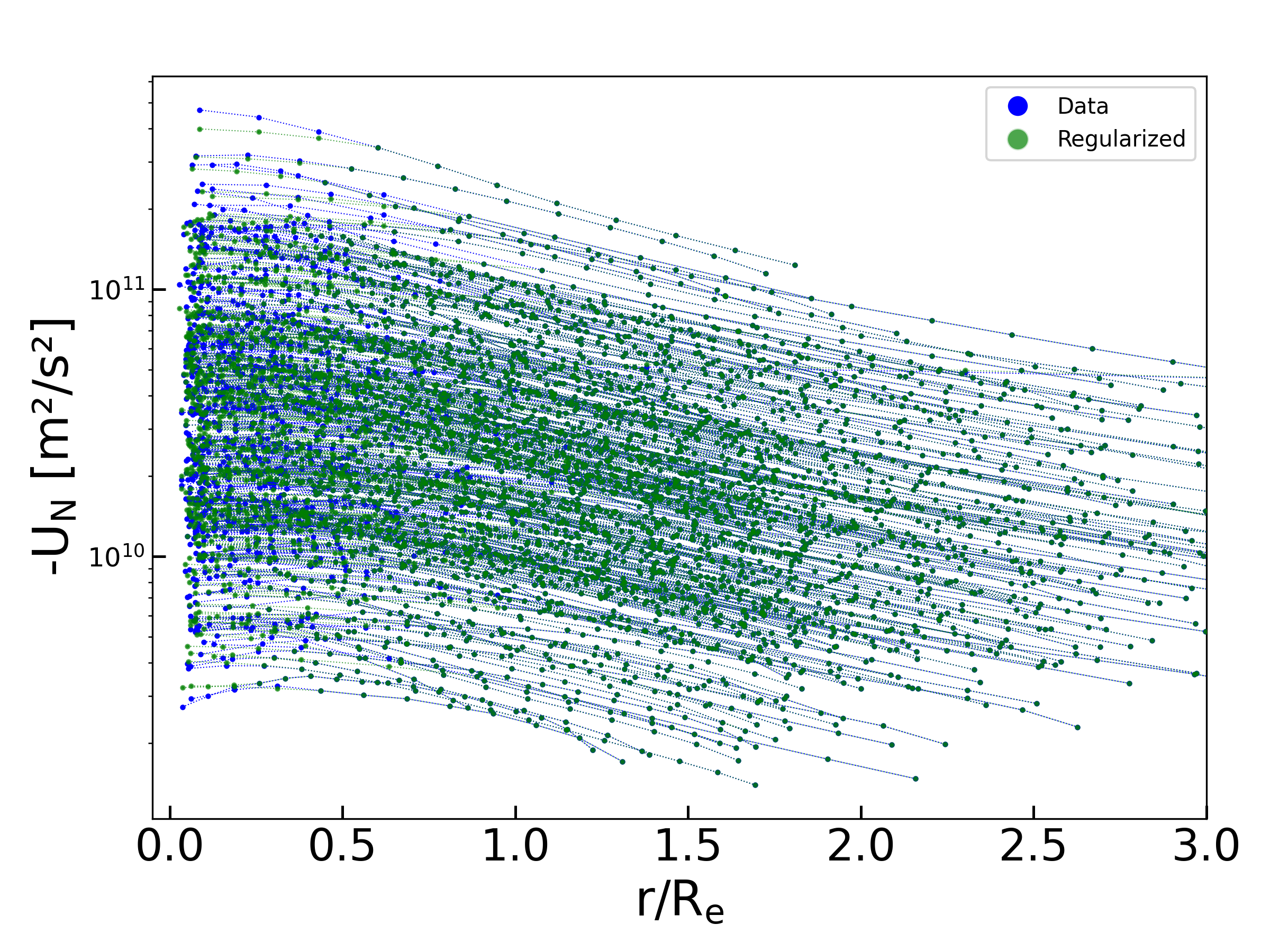}}
\subfloat[Acceleration $a_N$ of 345 galaxies]{
  \includegraphics[width=\columnwidth]{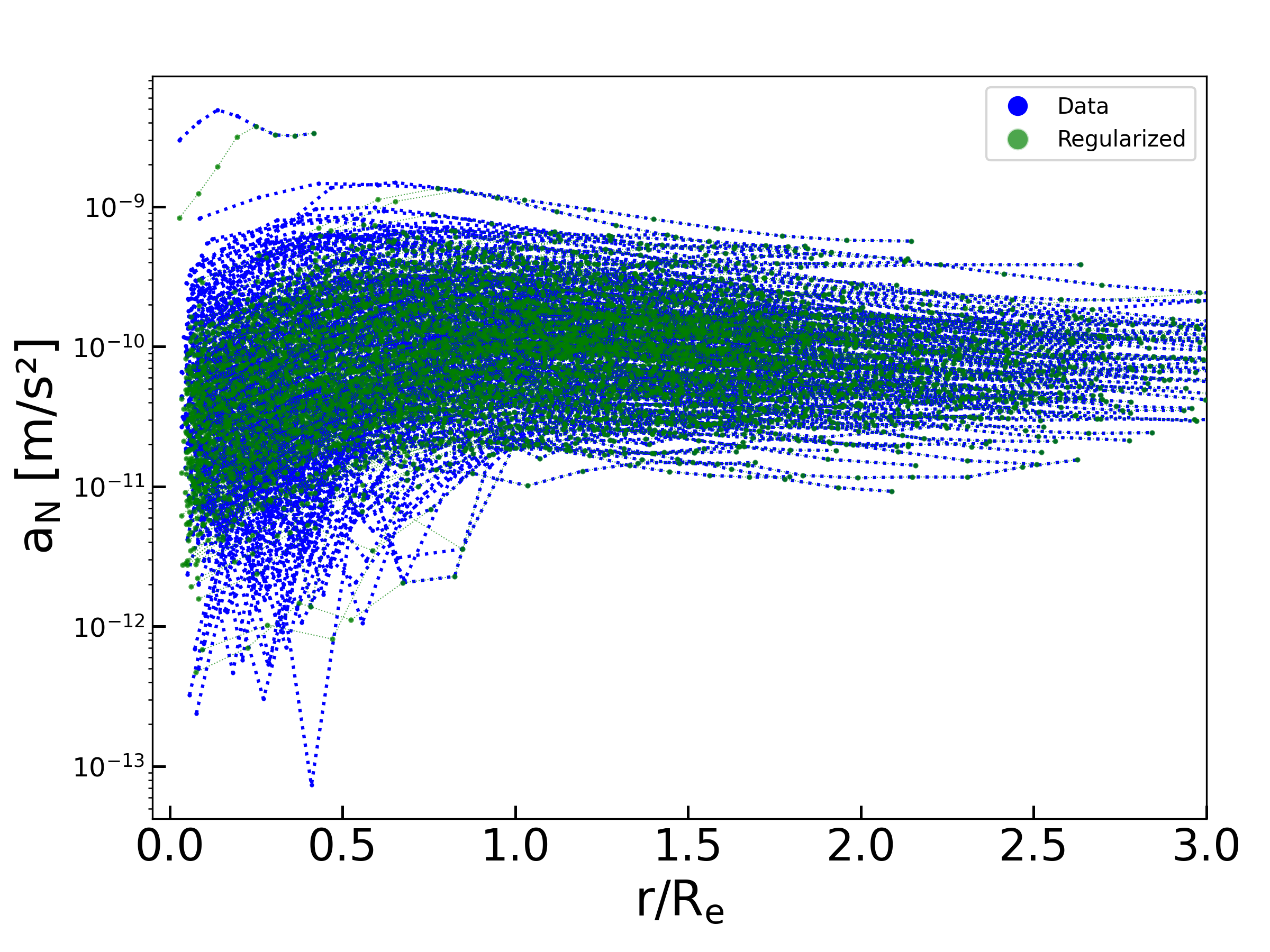}}
\caption{Radial profiles of the Newtonian gravitational potential $U_N$ (a) and the corresponding Newtonian acceleration $a_N$ (b) for our sample of 345 MaNGA galaxies. Blue points show the values calculated numerically from the Poisson equation, while green points show the values after applying the central regularization described in Fig. \ref{fig:pot_reg}. The radius is normalized by the effective radius $R_e$.}
\label{fig:U_aN}
\end{figure*}

\subsection{Expected acceleration $a_N$}

The expected Newtonian acceleration $a_N$ is defined by the derivative of a Newtonian potential from the galaxy's mass distribution and Newton's law of gravitation.

We calculate the gravitational disk potential $U_N$ at a position $\vec q$ in spherical coordinates. 
To this end, we parameterize the position of observation  $\vec q$ and the position of mass elements $\vec r$ using
\begin{align}
\vec q  & = (\rho\ \sin \theta\ \cos\phi_\circ,\ \rho\ \sin\theta\ \sin\phi_\circ,\ \rho\ \cos\theta), \\
\vec r  & = (r\ \cos\phi,\ r\ \sin\phi,\ 0).
\end{align}
We numerically evaluate $dU_N$ sourced by mass elements $dm(\vec r)$ in a ring: 
\begin{align}
dU_N(\vec q) &= -G \int_0^{2\pi} \frac{dm(\vec r)}{|\vec{q}-\vec{r}|}\ d\phi  \\
           &= -G \int_0^{2\pi} \frac{dm(\vec r)}{\sqrt{r^2+\rho^2-2\, r\,\rho\, \sin\theta \, \cos({\phi-\phi_\circ)}}}\ d\phi,
\end{align}
where $\phi$ is the azimuthal angle in the ring in the equatorial plane, $\theta$ denotes the inclination of $\vec q$.
The disk potential $U_N(\vec q)$ is computed by adding the gravitational contributions $dU_N(\vec q)$ from all mass elements $dm(\vec q)$ in the disk, 
excluding the singular position $\vec r=\vec q$ itself. 
To take into account gas and dust masses, we add 10\% of the stellar mass to estimate the total baryonic mass potential.

Focusing on dynamics in the galactic plane,  $\theta=90^\circ$, and a single radial direction, $\phi_\circ = 0$, we arrive at the following
\begin{align}
U(\vec q) = -G \int_0^R\int_0^{2\pi} \frac{dm(\vec r)}{\sqrt{r^2+\rho^2-2\, r\, \rho\, \sin\theta \, \cos\phi}}\ d\phi\ dr,
\label{eq:potential}
\end{align}
where $\vec r\ne \vec q$ is understood in the numerical quadrature, that is, $\rho \neq r\,\cos\phi$.

For galaxies whose kinematic centers appear to be slightly offset from their photometric centers, we recalculate the potential by shifting the center by approximately $\pm2$ pixels. This test confirms that these small offsets have a negligible impact on the derived potential.

In high-inclination galaxies in particular, the derived gravitational potential shows an apparent upturn in the innermost radial regions (Fig. \ref{fig:pot_reg} (a)). 
For a finite density $\rho$, the gravitational potential $U_N$ is regular at the center, as implied by the Poisson equation, 
$\nabla^2 U = - 4\pi G \rho$. 
Therefore, we regularize the central potential by imposing the symmetry 
\begin{eqnarray} 
U_N(\vec q)=U_N(-\vec q)
\label{EQN_sym}
\end{eqnarray}
about $\vec q=0$, by applying a second-degree polynomial fit to the innermost region 
to ensure consistency with regular solutions to the Poisson equation. 

Fig. \ref{fig:pot_reg} (b) shows that some galaxies exhibit relatively deep central potentials that lie below the profiles obtained from the regularization.  
Although the regularization (Eq. \ref{EQN_sym}) appears effective, 
further investigation into the origin of these anomalies is perhaps warranted, 
as their origin remains unclear and may involve systematic 
effects associated with data reduction or pixelation in the raw data.

The gradient of the Newtonian gravitational potential $U_N$ defines the expected radial acceleration $a_N=-U_N^\prime$. 
Fig. \ref{fig:U_aN} shows $U_N$ and $a_N$ for our sample of $N=345$ MaNGA galaxies as a function of radius normalized by the effective radius.
\begin{figure*}
\centering
\subfloat[]{
  \includegraphics[width=\columnwidth]{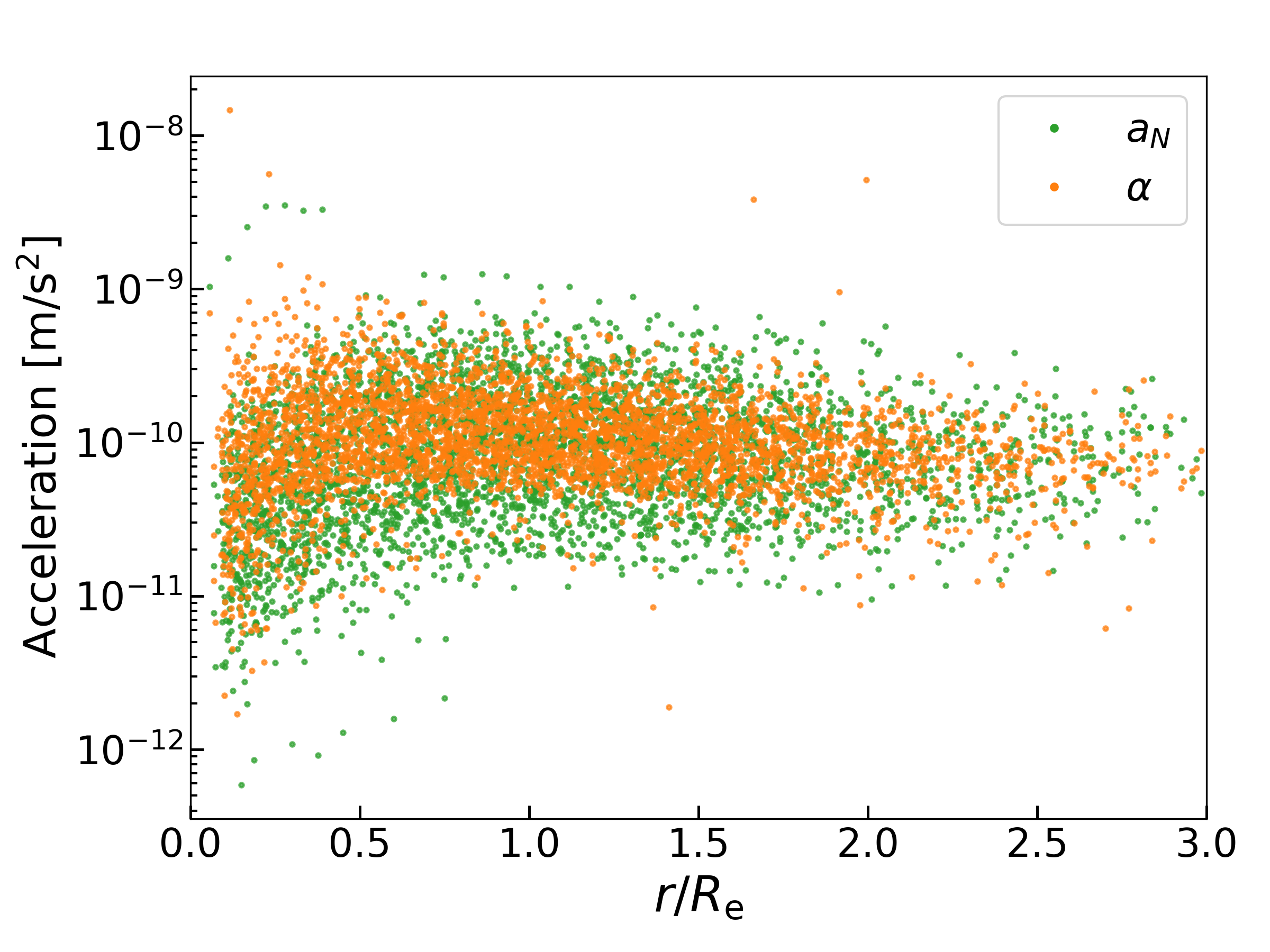}} 
\subfloat[]{
  \includegraphics[width=\columnwidth]{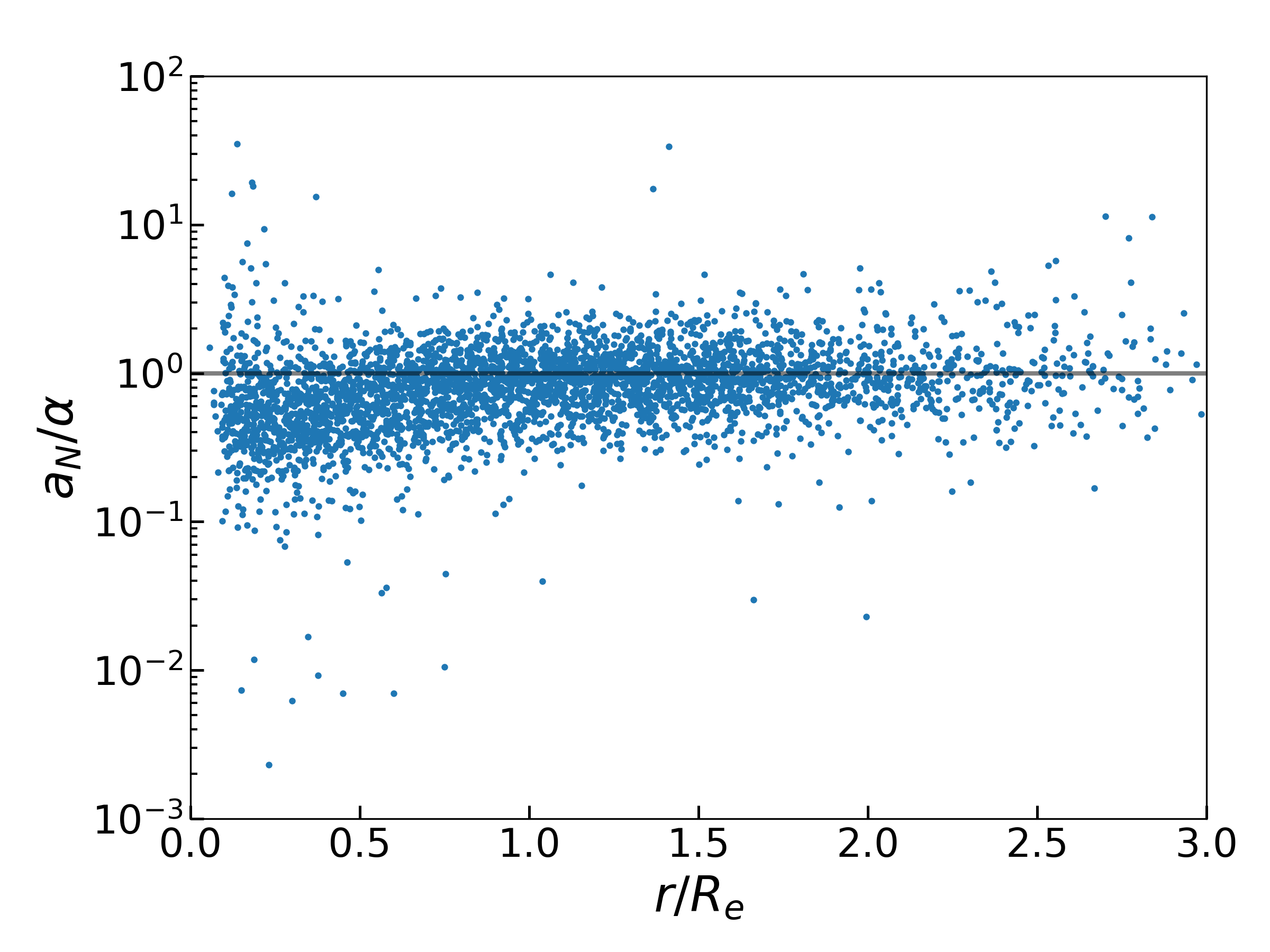}} 
  \vspace{-4mm}
\subfloat[]{
  \includegraphics[width=\columnwidth]{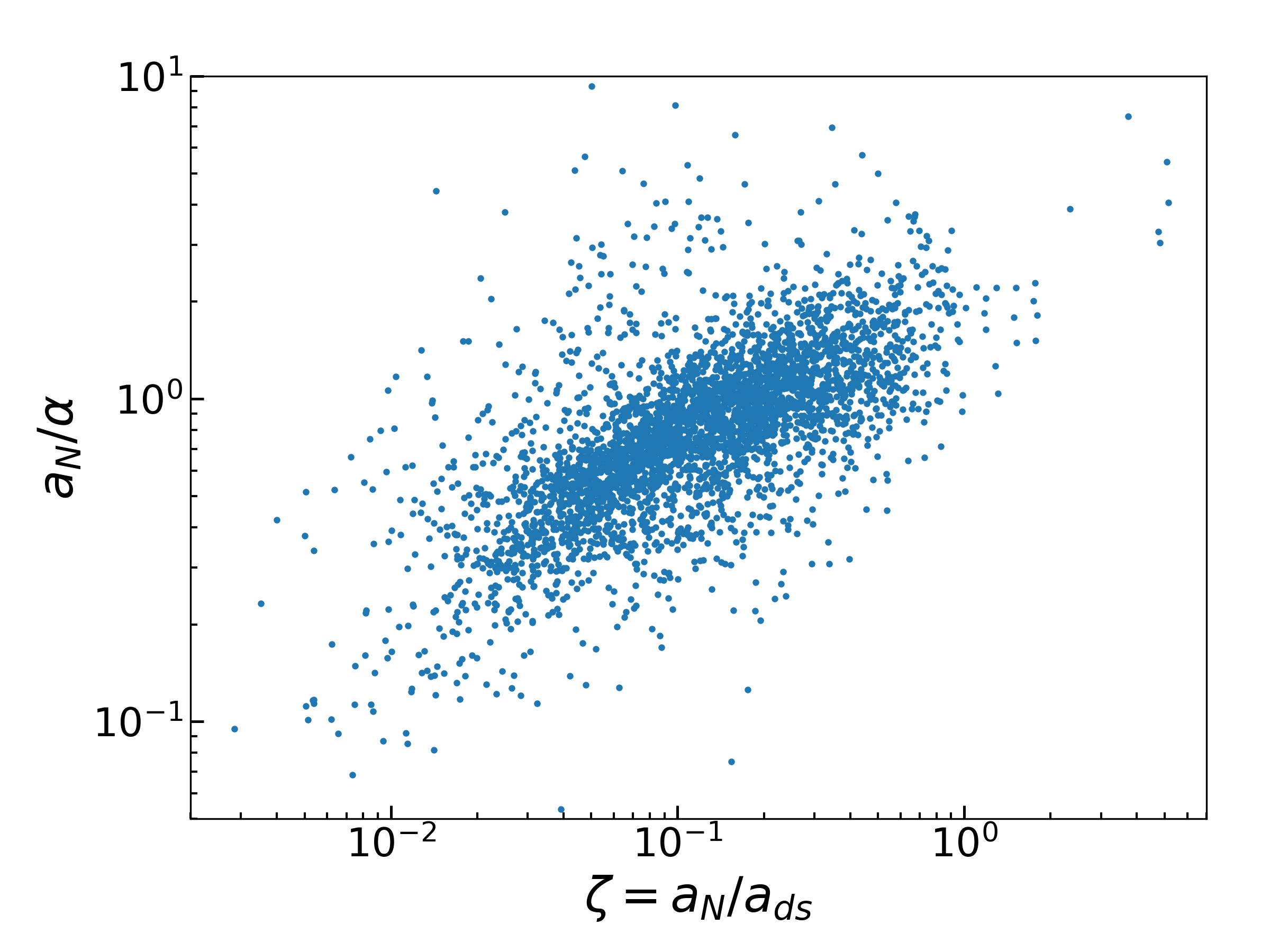}} 
\subfloat[]{
  \includegraphics[width=\columnwidth]{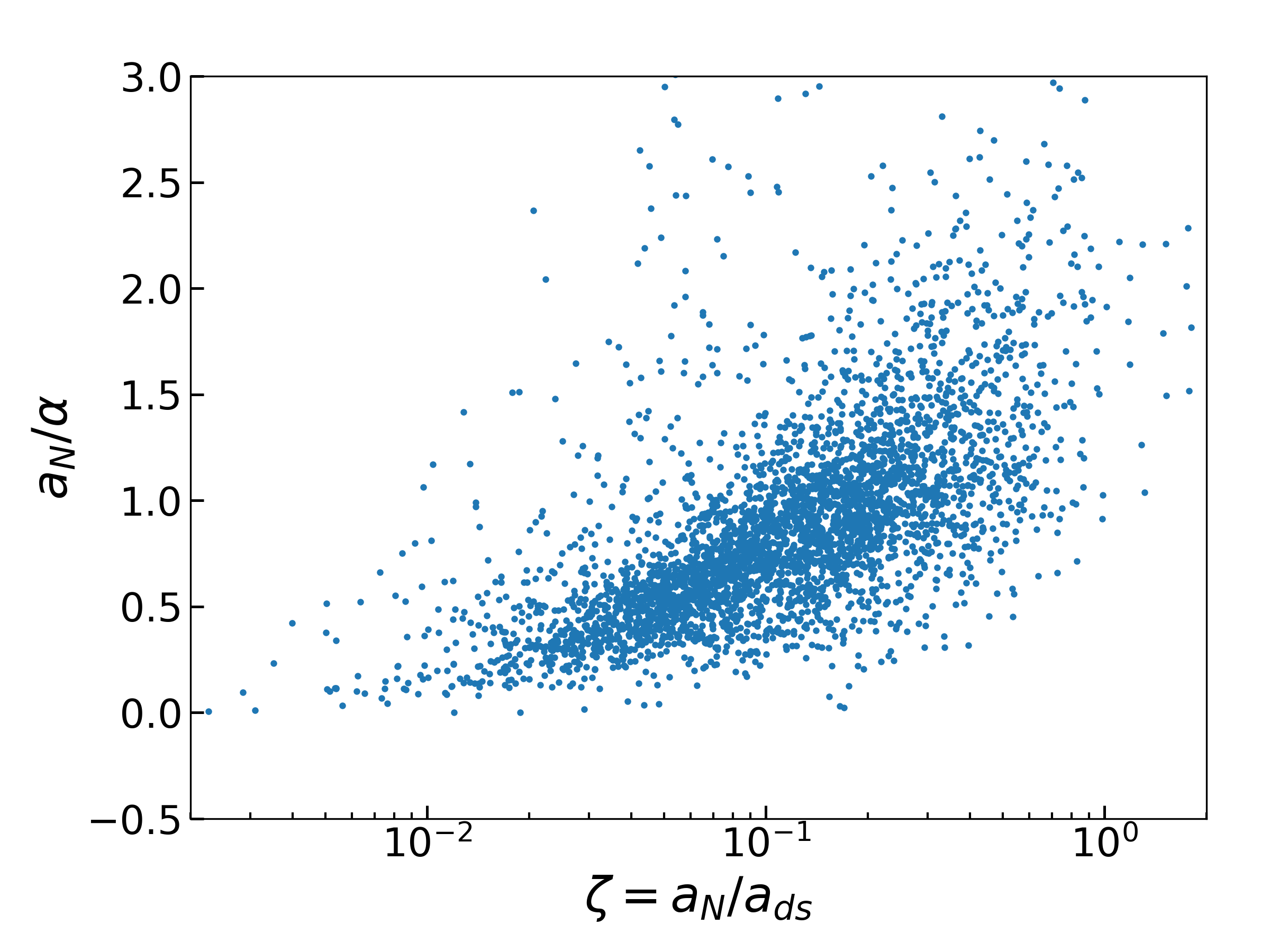}} 
\caption{Distribution of the Newtonian acceleration $a_N$ and the observed centripetal acceleration $\alpha$ for the MaNGA sample. (a) $a_N$ (green) and $\alpha$ (orange) as functions of the normalized galactocentric radius $r/R_e$. (b) The acceleration ratio $a_N/\alpha$ as a function of $r/R_e$. (c) $a_N/\alpha$ as a function of the dimensionless acceleration $\zeta=a_N/a_{dS}$ on logarithmic axes. (d) Same as (c), with $a_N/\alpha$ shown on a linear scale.}
\label{fig:normalized_accelerations}
\end{figure*}

\subsection{Acceleration $\alpha$ from line-of-sight circular velocities}

MaNGA provides 2D kinematic maps of both stars and ionized gas from integral field units (IFUs) observation \citep{2015ApJ...798....7B, 2016AJ....152...83L}. 
From MaNGA velocity fields, we retrieve galaxy rotation curves along the estimated PA \citep{2025NewA..11702360L}. 

Gas and stellar rotational velocity are generally different, reflecting their distinct dynamical behaviors in a galaxy. 
Stellar motions follow the principle of \textit{collisionless} dynamics governed by gravitational interactions, while gas obeys the physics of \textit{collisional} fluid dynamics, subject to pressure and dissipation. In rotationally supported disks, gas generally provides a closer approximation to the circular velocity than the mean stellar rotation, owing to its typically lower velocity dispersion. Nevertheless, gas motions may also be affected by pressure support and non-circular motions \citep{2010ApJ...721..547D, 2024MNRAS.531.1592B}.

In this study, we assume that the gas rotational velocity approximates the circular velocity. We therefore use line-of-sight gas velocity fields to derive the observed centripetal acceleration $\alpha = V_c^2/r$, where $V_c$ is the inferred circular velocity at radius $r$, obtained by de-projecting the line-of-sight gas velocity using the inclination angle.

\section{A tale of two accelerations} 
\label{result}

\subsection{Results}
\begin{figure*}
\subfloat[$a_N/\alpha$ versus $a_N/a_{dS}$ \label{fig:MaNGA}]{
\includegraphics[width=\columnwidth]{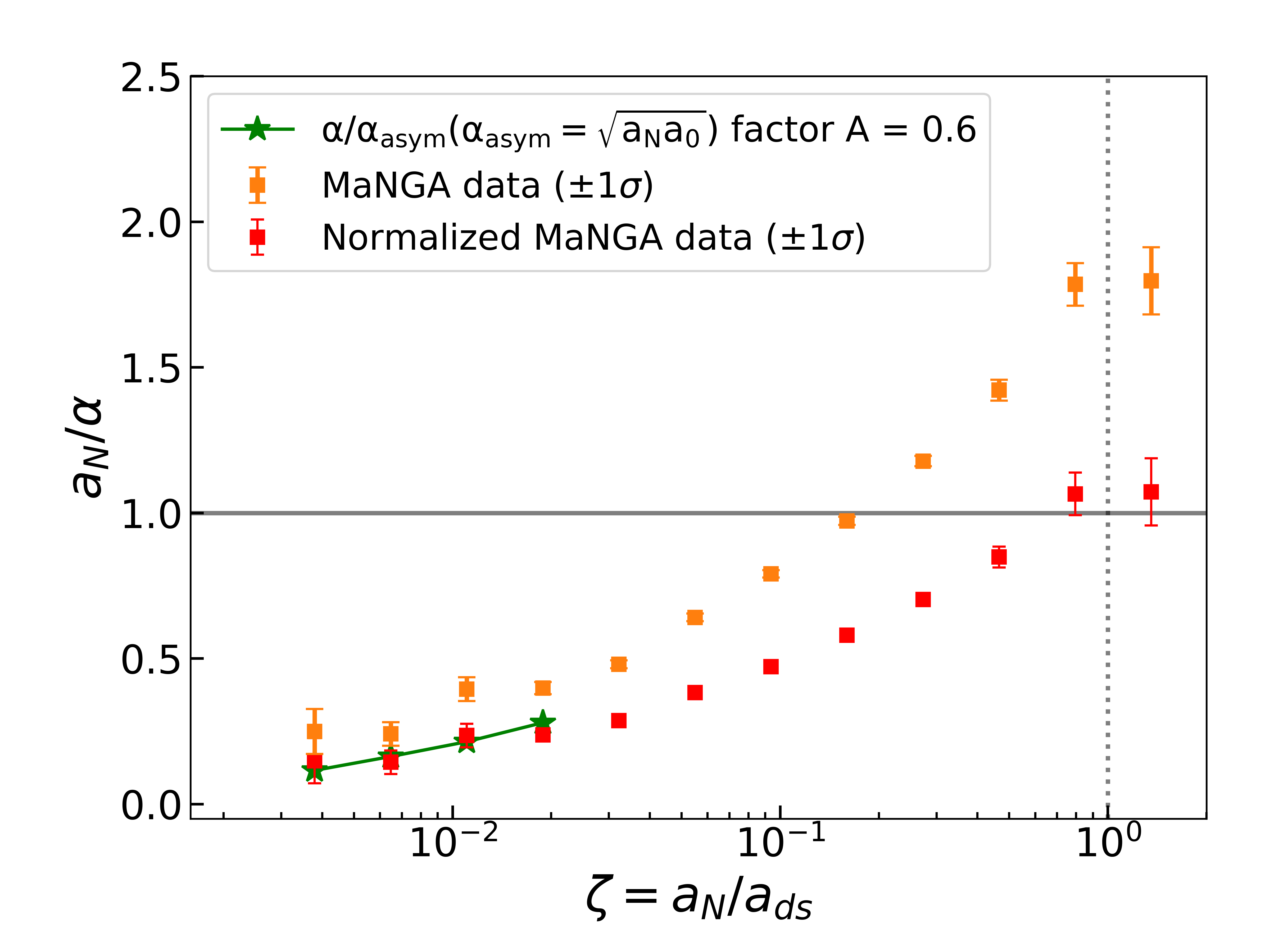}} 
\subfloat[Normalization factor $A$ \label{fig:factor A}]{
\includegraphics[width=\columnwidth]{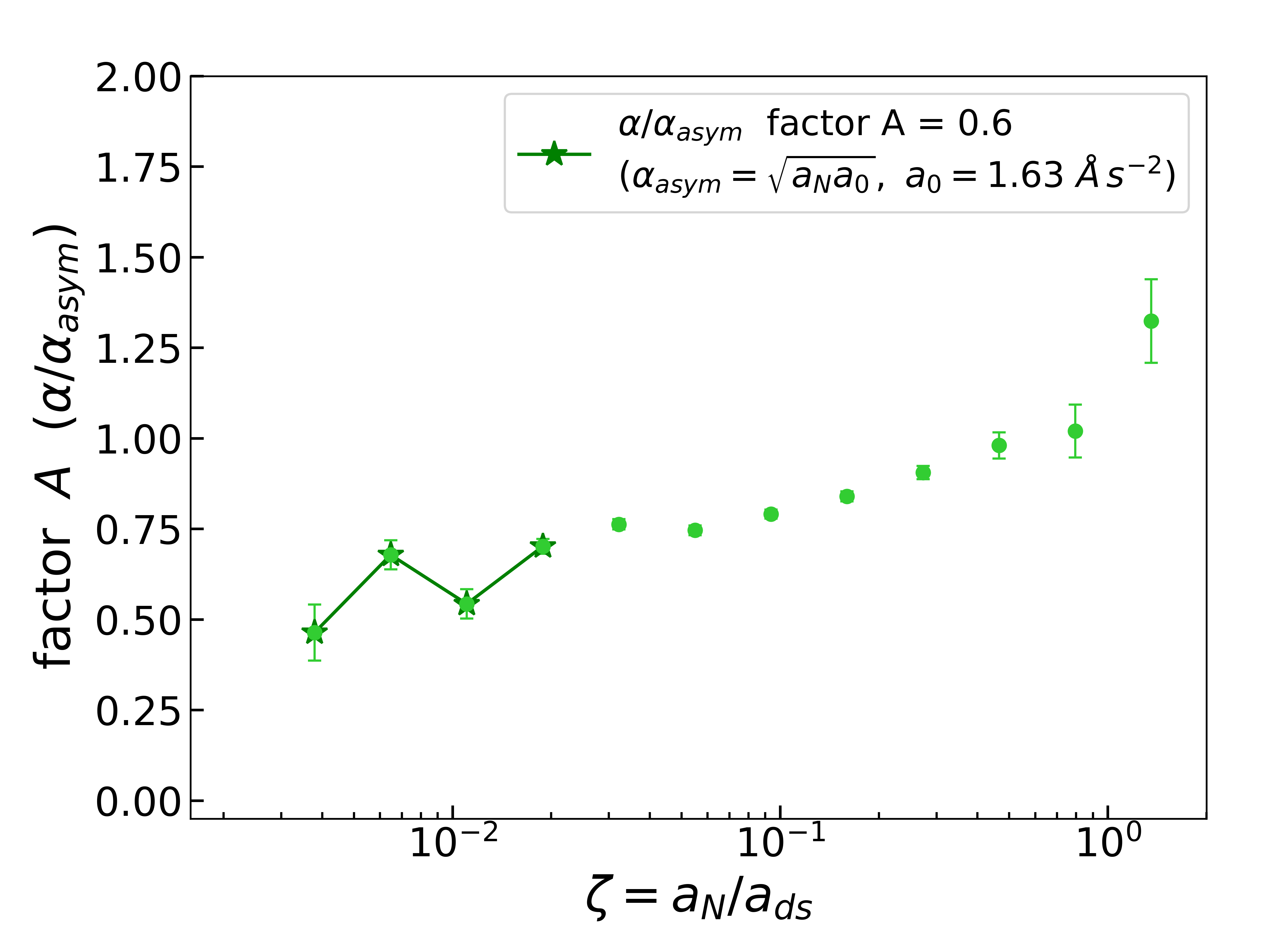}} 
\caption{Binned measurements of the acceleration ratio $a_N/\alpha$ and their asymptotic normalization. (a) $a_N/\alpha$ as a function of the dimensionless acceleration $\zeta = a_N/a_{dS}$. Orange squares show the MaNGA measurements before normalization, and red squares show the measurements normalized by the asymptotic acceleration $\alpha_{asym}=\sqrt{a_Na_0}$. Green stars indicate the four bins used to determine the normalization factor $A=\alpha/\alpha_{asym}$. The error bars represent the standard error of the mean $S_E$ of $a_N/\alpha$ in each bin. (b) Normalization factor $A$ as a function of $\zeta$, with the four green stars corresponding to the bins used to obtain the mean normalization factor $\bar{A}=0.6$.}
\label{fig:binned}
\end{figure*}

\begin{figure}
\centering
\includegraphics[width=\linewidth]{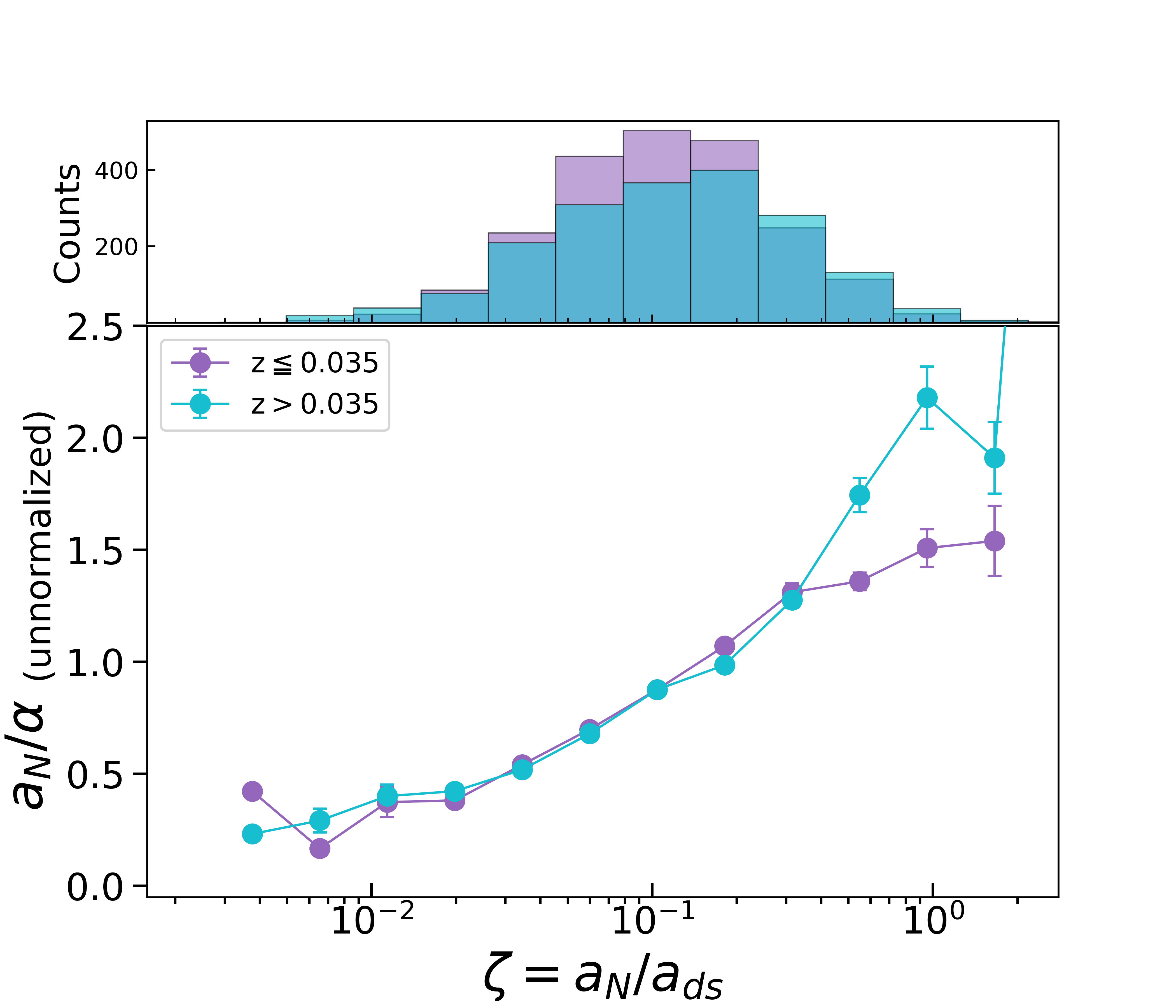} 
\caption{
Comparison of the acceleration ratio $a_N/\alpha$ for two redshift subsamples of MaNGA galaxies. 
The lower panel shows the binned measurements for galaxies at $z \leq 0.035$ (purple) and $z>0.035$ (cyan) as functions of the dimensionless acceleration $\zeta=a_N/a_{dS}$. 
The upper panel shows the corresponding bin sizes over $\zeta$ for these two subsamples.
The error bars represent the standard error of the mean (SEM) of $a_N/\alpha$ in each bin. 
The two subsamples show consistent trends over 
$10^{-2}\lesssim \zeta<1$. 
At the edges, however, statistical uncertainties become large, where data are rather sparse due to the split into two subsamples.}
\label{fig:sample_redshift}
\end{figure}

Fig. \ref{fig:normalized_accelerations} shows the comparison of the two accelerations $a_N$ and $\alpha$. The first row on the left  shows $\alpha$ (orange) derived from  de-projected line-of-sight circular velocity $V_c$ and $a_N$ (green) obtained from baryonic mass distribution, plotted with respect to radius normalized by effective radius, $R_e$. 
The results show appreciably more scatter in $a_N$ than in $\alpha$. 
This larger scatter may arise from the more complex derivation of $a_N$, which involves photometric measurements, model-dependent $M_*/L$ estimates from stellar population synthesis, and numerical calculation of the gravitational potential. In contrast, $\alpha=V^2/r$ is derived more directly from the observed gas velocity filed after de-projection.

The right panel of the first row of Fig. \ref{fig:normalized_accelerations} shows $a_N/\alpha$ as a function of normalized radius $r/R_e$. 
To study a possible sensitivity to background cosmology, we also plot $a_N/\alpha$ as a function of $\zeta$ \citep{van18} in the second row of Fig. \ref{fig:normalized_accelerations}. 

Fig. \ref{fig:binned} (a) shows binned $a_N/\alpha$ measurements as a function of $\zeta$.
Binning is performed by applying a linear fit in the log-log plane and selecting data points within $3\sigma$ of the fit. In Fig. \ref{fig:binned} (a), the orange data points represent the binned data before normalization, while the red data points show the data after 
normalization, discussed next.

The statistical uncertainty of each binned measurement is estimated using the standard error of the mean, $S_E=s/\sqrt{N}$, 
where s is the standard deviation of $a_N/\alpha$ and $N$ is the number of data points in each bin.

\begin{figure*}
\centering
\includegraphics[scale=0.72]{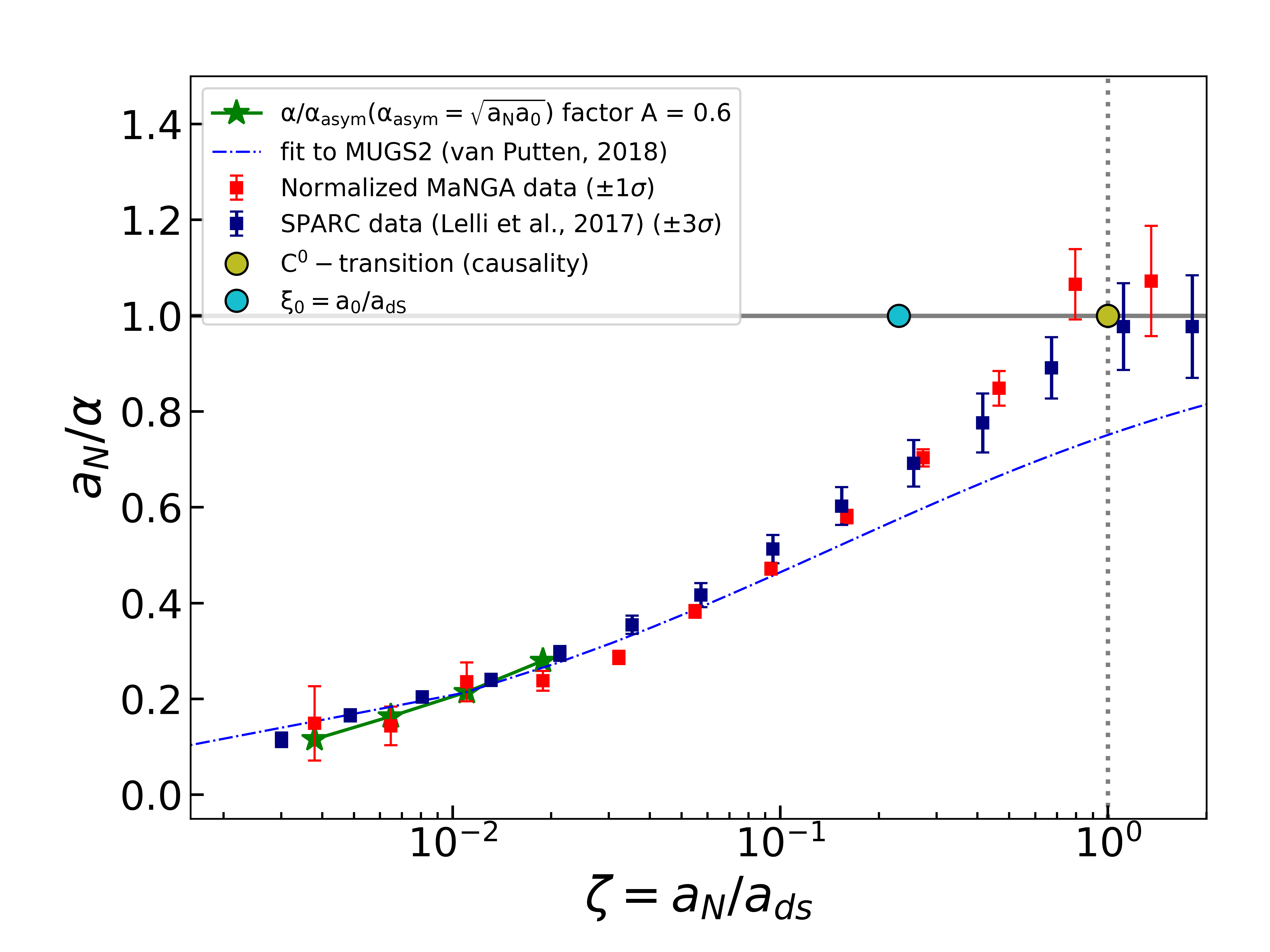} 
 \caption{
  Normalized acceleration ratio 
 $a_N/\alpha$ as a function of 
 $\zeta = a_N/a_{dS}$ for our sample of $N=345$ MaNGA spiral galaxies (red squares). 
 Navy squares refer to SPARC  \citep{2017ApJ...836..152L}, 
 and green stars refer to the four MaNGA bins used to determine the asymptotic normalization factor $\bar{A}=0.6$ based on bTFR. 
 Error bars for MaNGA represent the standard error of the mean $S_E$ of $a_N/\alpha$ in each bin, 
 while those for SPARC represent $3\sigma$ uncertainties.
 The blue dash-dotted line shows a fit to the MUGS2 $\Lambda$CDM galaxy models \citep{2017ApJ...835L..17K}, 
 given by 
 ${a_N}/\alpha = \left(\frac12+\sqrt{\frac14+\frac{2}{x}+\frac{1}{\sqrt{x}}}
 \right)^{-1}$ with $x=4\pi\zeta$ and $2/x$  term correcting the expression in \citet{van18}.
Highlighted is the location of an effectively sharp $C^0$-transition to anomalous dynamics at $\zeta=1$ distinct from $\zeta_0=a_0/a_{dS}\simeq0.23$ \citep{van26}, indicated by the filled circles (yellow, respectively, blue).}
\label{fig:final_plot}
\end{figure*}

\subsection{Asymptotic normalization}
\label{sect.norm}

We normalize our data points in the asymptotic regime of weak gravitation parameterized by bTFR, 
shown by the green line in Fig. \ref{fig:binned} (a). 
The asymptotic normalization by ${\alpha_\mathrm{asym}}/{\alpha}$,
where $\alpha_\mathrm{asym} = \sqrt{a_0 a_N}$ 
describes (b)TFR \citep{1983ApJ...270..371M} with
\begin{eqnarray}
a_0\simeq 1.63\times 10^{-10} \, {\rm m/s^2} \ll a_{dS},
\label{EQN_a0}
\end{eqnarray}
is robustly supported by the consistency between recent weak lensing measurements and theory, by quantitative agreement on the asymptotic scale $a_0$ \citep{2024ApJ...969L...3M, 2025ApJ...982...70M} predicted by sensitivity to background in late-time cosmology \citep{van17b,van26}.

Therefore, our $a_N/\alpha$ data are
normalized by $\alpha_{asym}/\alpha$. And it can be parameterized by the factor $A$ as defined below
\begin{eqnarray}
A = \frac{\alpha}{\alpha_\mathrm{asym}}.
\label{EQN_A}
\end{eqnarray}
This normalization effectively corrects for various uncertainties in our analysis. 
In applying Eq. (\ref{EQN_A}), 
we neglect higher-order corrections, given $\zeta$-values from rotation curves that, while small, do not reach those probed by weak lensing \citep{van18a}.

Fig. \ref{fig:binned} (b) shows that $A$ fluctuates significantly at the leftmost tail, where data are particularly sparse. We therefore consider a mean $\bar{A} = 0.6$ over four binned data points shown.

Fig. \ref{fig:final_plot} shows binned MaNGA data, calibrated in the weak gravitational regime using  aforementioned bTFR by red data points. 
Following \citet{van18}, these calibrated MaNGA measurements are compared with the SPARC measurements \citep{Lelli_2016} shown as navy data points, 
alongside MUGS2 \citep{2010MNRAS.408..812S} $\Lambda$CDM galaxy models shown as a dashed curve.

We summarize our binned MaNGA data of Fig. \ref{fig:final_plot} in Table 1.
As a function of $\ln\zeta$, these MaNGA data are effectively interpolated by a quadratic polynomial over $\zeta\le 1$,
\begin{eqnarray}
P_2(\ln\zeta)
=0.0280\,(\ln\zeta)^2
+0.3234\,\ln\zeta
+1.0835,
\label{eq:quad_fit}
\end{eqnarray}
included in the last two columns in Table \ref{tab:quad_fit}.
For binned data in $\zeta>1$ from MaNGA and SPARC combined, 
the inverse-variance-weighted mean is $0.9813\pm0.0238$ at $\bar{\zeta}=1.3876$ , consistent with unity to within $0.79\sigma$.

\subsection{Comparison with SPARC}
Fig. \ref{fig:final_plot} highlights the coincidence between the calibrated MaNGA and the SPARC data, which is significant because of the essentially non-overlapping and independently selected galaxy samples. 

The main differences between the MaNGA and SPARC samples are as follows. 
SPARC rotation curves derive from HI observations. Of those, 56 galaxies ($\sim 1/3$ of SPARC) have hybrid rotation curves combining $H_\alpha$ data in the inner regions of the galaxies with HI data in the outer parts of the galaxies. 
SPARC uses {\it Spitzer} near-infrared (NIR) surface photometry (K-band or 3.6\,$\mu$m) for mass modeling with a constant $M_*/L$ ratio, whereas our stellar mass distribution is derived from spatially resolved $i$-band $M_*/L$ ratio estimates obtained through 
PCA-based spectral-fitting using a library of 40,000 synthetic spectra \citep{2019ApJ...883...82P}. 
SPARC includes a broad range of late-type galaxies, from spirals to irregulars, whereas our sample is restricted to late-type galaxies with more tightly controlled morphological and kinematic properties as illustrated in \S2.
\begin{table}
\centering
\caption{ Binned MaNGA data, a  quadratic polynomial approximation $P_2(\ln\zeta)$ over $\zeta\le 1$
(Eq. \ref{eq:quad_fit}), and its residual $\Delta=P_2(\ln\zeta)-a_N/\alpha$.}
\label{tab:quad_fit}
\begin{tabular}{ccccc}
\hline
$\zeta$ & $a_N/\alpha$ & $\sigma$ &
$P_2(\ln\zeta)$ & $\Delta$ \\
\hline
0.0038 & 0.1491 & 0.0775 & 0.1507 &  0.0016 \\
0.0065 & 0.1439 & 0.0402 & 0.1647 &  0.0208 \\
0.0110 & 0.2358 & 0.0404 & 0.1947 & -0.0411 \\
0.0189 & 0.2379 & 0.0208 & 0.2407 &  0.0027 \\
0.0322 & 0.2866 & 0.0139 & 0.3027 &  0.0161 \\
0.0549 & 0.3828 & 0.0132 & 0.3807 & -0.0021 \\
0.0937 & 0.4719 & 0.0126 & 0.4747 &  0.0028 \\
0.1599 & 0.5807 & 0.0139 & 0.5847 &  0.0040 \\
0.2729 & 0.7032 & 0.0181 & 0.7107 &  0.0075 \\
0.4658 & 0.8486 & 0.0362 & 0.8527 &  0.0041 \\
0.7949 & 1.0654 & 0.0733 & 1.0107 & -0.0547 \\
1.3566 & 1.0725 & 0.1152 & - &  - \\
\hline
\end{tabular}
\end{table}

\subsection{Robustness across primary and secondary subsamples}
We also applied our analysis following a split of our subsample into primary and secondary samples (Fig. \ref{fig:sample_stat}) and two redshift bins divided across $z=0.035$ (Fig. \ref{fig:sample_redshift}).
As this effectively halves the number for each group, only a few data points are left at the edges $\zeta<10^{-2}$ and $\zeta\gtrsim 1$. The results are consistent with Fig. \ref{fig:final_plot} across $10^{-2}\lesssim \zeta <1$. 
This is expected based on the negligible redshifts at hand, leaving potential redshift trends essentially undetectable in the present MaNGA samples.

\section{Discussion} 
\label{sect:discuss}

Extending causality to the inertial mass in Newton's second law of motion \citep{van17a} 
– beyond Newtonian equality with rest mass – 
may account for the observed rotation curves from Newtonian to weak gravitation regime in galaxy dynamics. For $\zeta < 1$, it predicts that $m^\prime$ may drop below the gravitational mass $m$ distinct from Newton's closure $m^\prime=m$ in gravitational interactions $\zeta \ge 1$. 

Observationally, weak gravitation in galaxy dynamics is parameterized by (at least) {\it two} scales of acceleration (Fig. \ref{fig:final_plot}): the de Sitter scale $a_{dS}$ marking a relatively sharp, essentially $C^0$-transition across $\zeta=1$ to anomalous behavior in departure of Newtonian dynamics; and the asymptotic scale $a_0\ll a_{dS}$ parameterizing bTFR in $\zeta\ll 1$. 

Our MaNGA result exhibits these two acceleration scales: $a_0$, which sets the normalization in the asymptotic regime, and $a_{dS}$, across which the observed galaxy dynamics becomes anomalous with a significant departure from the MUGS2 $\Lambda$CDM galaxy models.
The separation between the SPARC measurements and the MUGS2 $\Lambda$CDM galaxy models around $\zeta=1$ was previously reported at the $6\sigma$ level by \citet{van18}. Our calibrated MaNGA measurements are in close agreement with the SPARC measurements in this regime.

In light of the intrinsic diversity of individual galaxies, we control intrinsic scatter by selecting a morphologically and kinematically controlled sample, including the requirement of  PA consistency in \citet{2025NewA..11702360L}. 

Fig. \ref{fig:final_plot} quantifies the resulting galaxy dynamics inferred from the photometric and spectroscopic MaNGA data, 
with error bars representing the standard error of the mean $S_E$ of binned data. 
These error bars characterize the statistical uncertainties of the binned measurements but do not account for systematic uncertainties arising cumulatively from a number of inherent observational challenges and data reductions, notably also from model-dependent $M_*/L$ ratios based on stellar population synthesis (SPS), star formation history (SFH; \citealt{Conroy13,Zibetti09}), and gas fractions.

Our result allows a new window to finite sensitivity to background cosmology 
through
$a_{dS}$ and $a_0$ 
on the basis of present cosmological parameters \citep{van17b,van26}.
This can possibly be turned around in
probing background cosmology by galaxy dynamics with novel prospects for cosmological parameter estimation.

\section{Conclusions and Outlook}

Fig.~\ref{fig:final_plot} highlights the 
$a_N=a_{dS}$ ($\zeta=1$) 
marking the location of a sharp, effectively $C^0$-transition to anomalous galaxy dynamics, distinct from 
$a_N=a_0$ $(\zeta_0=a_0/a_{dS}\simeq 0.23$).
We identify $a_{dS}$ as the causality scale that constrains the nonlocal origin of inertia by the background cosmology, alongside a distinct asymptotic acceleration scale $a_0 \ll a_{dS}$.
Observations from independent analysis of MaNGA and SPARC 
thus provide significant support for galaxy dynamics tracing background cosmology.

Our result and interpretation suggest possible future studies on redshift dependence in these two scales $a_{dS}$ and $a_0$.
Specifically, an extension over a finite redshift depth may enable a probe of the redshift dependence of the $C^0$ transition at $\zeta=1$, 
through the de Sitter scale $a_{dS}=cH(z)$.
bTFR, in contrast, traces the asymptotic regime of low acceleration ($a \ll a_{dS}$), where galaxy dynamics approach scale-invariance, 
with further redshift dependence on the deceleration parameter.

For example, in the late-time cosmology model $J$CDM \citep{van25}, $H_0=\sqrt{6/5}H_0^{\rm Planck}\simeq 73.8\,{\rm km\,s^{-1}Mpc^{-1}}$
is consistent with the Local Distance Ladder \citep{van25}, with 
$a_0=(c^2/2\pi)\sqrt{J}$ parameterized by the Schouten trace $J=(1-q)H^2/c^2$ \citep{van24b}, consistent with weak lensing \citep{van26}. 
Measurements of $(a_0,a_{dS})$ in low-$z$ galaxy dynamics hereby constrain background cosmology in $(H_0,q_0)$ \citep{san63,san70}.
To illustrate, local kinematic constraints $q_0 \simeq -1$ (with substantial uncertainty, \citet{cam20,des25}) obtain $\sqrt{1-q_0}\simeq\sqrt{2}$, yielding $\sqrt{1-q_0}\,a_{dS} = 2\pi a_0 \simeq 10^{-9}\,\mathrm{cm\,s^{-2}}$, i.e.,
$\zeta_0=a_0/a_{dS}\simeq 0.23$, consistent with asymptotic determinations from weak lensing
\citep{2024ApJ...969L...3M,2025ApJ...982...70M}. 

Extending the present work to galaxies across a finite depth in redshift may provide novel constraints on cosmological parameters independent of existing approaches. 
Based on scatter in the present results, this is expected to require a relatively large sample of galaxy samples with significant redshift depth. 
While outside the scope of the present work, such is potentially feasible with \cite{gen17,gen20,sha23,pug23}.

\section*{Acknowledgements}

We sincerely thank the anonymous Reviewer for thoughtful and constructive comments, which helped make this work more complete and provided an opportunity to strengthen the robustness of our analysis. This research is supported, in part, by NRF RS-2024-00334550.

\section*{Data Availability}

This article uses only public data published in the refereed literature and MaNGA DR 17.



\bibliographystyle{mnras}
\bibliography{ref} 



\section*{Supporting Information}

An animation of Fig. 1 is available online as
{\bf Fig1-Suppl.gif}.

\bsp	
\label{lastpage}
\end{document}